\documentclass[twocolumn,amsmath]{aastex701}
\usepackage{xurl}
\shorttitle{Asteroid Colors in Roman Commissioning Images}
\shortauthors{Xu \& Liu}
\begin{document}
\hypersetup{pdfauthor={Haichao Xu and Beibei Liu}}
\title{Jump Detection Can Redden Asteroid Colors in Roman Commissioning Images}
\author[orcid=0009-0008-1100-4580,gname=Haichao,sname=Xu]{Haichao Xu}
\affiliation{Institute for Astronomy, School of Physics, Zhejiang University, 866 Yuhangtang Road, Hangzhou 310058, China}
\email[show]{haichao\_xu@zju.edu.cn}

\author[orcid=0000-0001-5830-3619,gname=Beibei,sname=Liu]{Beibei Liu}
\affiliation{Institute for Astronomy, School of Physics, Zhejiang University, 866 Yuhangtang Road, Hangzhou 310058, China}
\email[show]{bbliu@zju.edu.cn}
\correspondingauthor{Haichao Xu and Beibei Liu}

\begin{abstract}
Near-infrared colors provide an efficient way of identifying compositionally unusual asteroids for spectroscopic follow-up. In particular, extremely red asteroids may preserve clues to the radial transport of primitive material in the early Solar System. Here we show that the Nancy Grace Roman Space Telescope's default commissioning pipeline introduces a systematic, artificial reddening of asteroid colors. As an asteroid crosses detector pixels, the ramp fitter mistakes its transient signal rises for cosmic-ray hits; because Roman's point-spread function is sharper at shorter wavelengths, short-wavelength light is clipped more heavily. In a controlled test on a bright asteroid, enabling jump detection alone inflates its apparent F213/F106 flux ratio more than threefold. Across 158 asteroid tracks, default photometry yields systematically redder F106$-$F213 colors than uniform-weight photometry, with a median offset of 0.63 mag. This offset is more pronounced for brighter asteroids. Adopting a color threshold of 0.50 mag redder than the Sun, we find that 62 of 71 securely identified asteroids qualify as red candidates in default photometry, but 94\% (58 of 62) no longer meet this criterion after reconstruction. Direct readout checks and flight-ramp injections confirm that reconstruction recovers most of the lost flux, while local sky noise limits faint-trail accuracy. However, without cosmic-ray rejection, unflagged transients in individual exposures can also produce extreme red outliers. We recommend cross-checking both reductions and inspecting individual exposures before interpreting asteroid colors. More broadly, our findings highlight the need for independent validation of moving-object colors in space-based infrared surveys.
\end{abstract}


\section{Introduction}
\label{sec:intro}
The Nancy Grace Roman Space Telescope offers new opportunities to discover and characterize faint asteroids \citep{Holler2018}. Visible and near-infrared reflectance spectra provide the basis for asteroid taxonomic classification \citep{DeMeo2009}, while broadband imaging surveys use colors to select candidates for spectroscopic follow-up \citep{Popescu2018}. In these surveys, a steep rise in reflectance toward longer wavelengths is a primary signature used to flag primitive, organic-rich, or rare asteroids \citep[e.g.,][]{2014Icar..229..392D, 2024PSJ.....5...80H}. In particular, some extremely red main-belt asteroids may originate in the outer Solar System \citep{2021ApJ...916L...6H}. Their abundance and orbital distribution could therefore provide valuable constraints on the radial transport of material during giant planet instability and migration \citep{2005Natur.435..459T, 2022Natur.604..643L}. An instrumental bias that preferentially removes short-wavelength light can mimic such red slopes and mislead target selection.

The effect originates in how Roman's Wide Field Instrument (WFI) reads its detectors. During an exposure, Roman's infrared detectors repeatedly measure the accumulated charge in each pixel \citep[e.g.,][]{2020JATIS...6d6001M}. For a stationary source, the accumulated charge increases approximately linearly with time, and the slope of this signal ramp gives the photon count rate. Several consecutive reads are averaged into a single measurement, known as a resultant \citep{2024PASP..136e4504S}. Cosmic-ray hits introduce abrupt steps in the accumulated charge, which the pipeline identifies as jumps and removes during ramp fitting \citep{BrandtFit2024,BrandtJump2024}. A moving asteroid, however, illuminates each pixel only briefly as it crosses the detector. The resulting rapid rise in accumulated charge can resemble a cosmic-ray hit, causing the pipeline to reject actual asteroid flux. The key distinction is that a cosmic-ray hit is localized, whereas a moving asteroid produces a sequence of correlated signal rises along its trajectory. Crucially, this self-flagging is wavelength-dependent: at fixed total flux and trail length, a narrower point-spread function (PSF) at shorter wavelengths concentrates more light into individual pixels, producing sharper jumps that are more readily clipped by the ramp fitter. Source brightness, angular speed, and filter throughput further modulate the loss.

Moving-source biases in non-destructive infrared ramps are emerging across space surveys. Flux losses from cosmic-ray rejection were anticipated for Roman before launch \citep{MasieroRamp2025}. Related effects have motivated moving-source ramp-fitting and group-differencing techniques for JWST observations \citep{Brandt2026,GirmeniaMetchev2026}. Euclid observations illustrate a complementary problem, in which onboard ramp processing can overestimate the fluxes of bright asteroids by approximately 0.2 mag \citep{2026arXiv261213845P}. In Roman's first public commissioning release, the Space Telescope Science Institute (STScI) noted that excess jump flags can be mitigated with an archived uniform-weight slope \citep{RDox2022}. In a contemporaneous analysis, \citet{SarinRoman2026} reported differences in jump-flagging rates across filters and F087 flux losses relative to readout differences. However, these studies did not establish how wavelength-dependent jump clipping distorts multi-band flight colors, how severely it alters follow-up target selection, or when STScI's uniform-weight workaround itself fails.

Here we address three questions. How does jump detection alter asteroid colors? How strongly does this bias affect the selection of red candidates for spectroscopic follow-up? And how reliably can the lost flux be recovered from archived Roman data? We investigate these questions using controlled reprocessing, population-level photometry, and synthetic-source injections into Roman commissioning observations.

\section{Controlled Level-1 Jump-Detection Test}
\label{sec:switch}

To test whether jump detection alone causes chromatic reddening, we conducted a controlled reprocessing of five sequential 120 s exposures of (67658)~2000~SQ$_{258}$ on detector WFI03 (trail length 14.4--14.6 pixels; seven resultants spanning 38 frames). All observations come from public commissioning programs 1020 and 1083 at the Mikulski Archive for Space Telescopes (MAST) and reflect \texttt{romancal}~1.2.0, \texttt{stcal}~1.21.0, and calibration context \texttt{roman\_0104.pmap}. In Roman's data products, Level-1 data contain the sequence of detector readouts, whereas Level-2 images provide calibrated count rates derived from these readouts.

We processed each Level-1 exposure through linearity correction and then performed likelihood-based ramp fitting twice on the same data, with \texttt{use\_ramp\_jump\_detection} enabled and disabled, respectively. All subsequent calibration steps (dark, astrometric, photometric, and flat-field corrections) were identical. Our default rerun reproduced archived Level-2 magnitudes accurately across 20 moving-source measurements. We measured trailed fluxes using 2.6-pixel-radius capsule apertures around each predicted trail segment \citep[e.g.,][]{2016AJ....151..158F} and subtracted a clipped local sky median. Within each aperture, we scaled the flux to account for unusable or saturated pixels, while retaining jump-flagged pixels. Finally, we applied empirical aperture corrections to obtain AB magnitudes \citep{1983ApJ...266..713O}.

\begin{figure*}[t]
\centering
\includegraphics[width=0.96\textwidth]{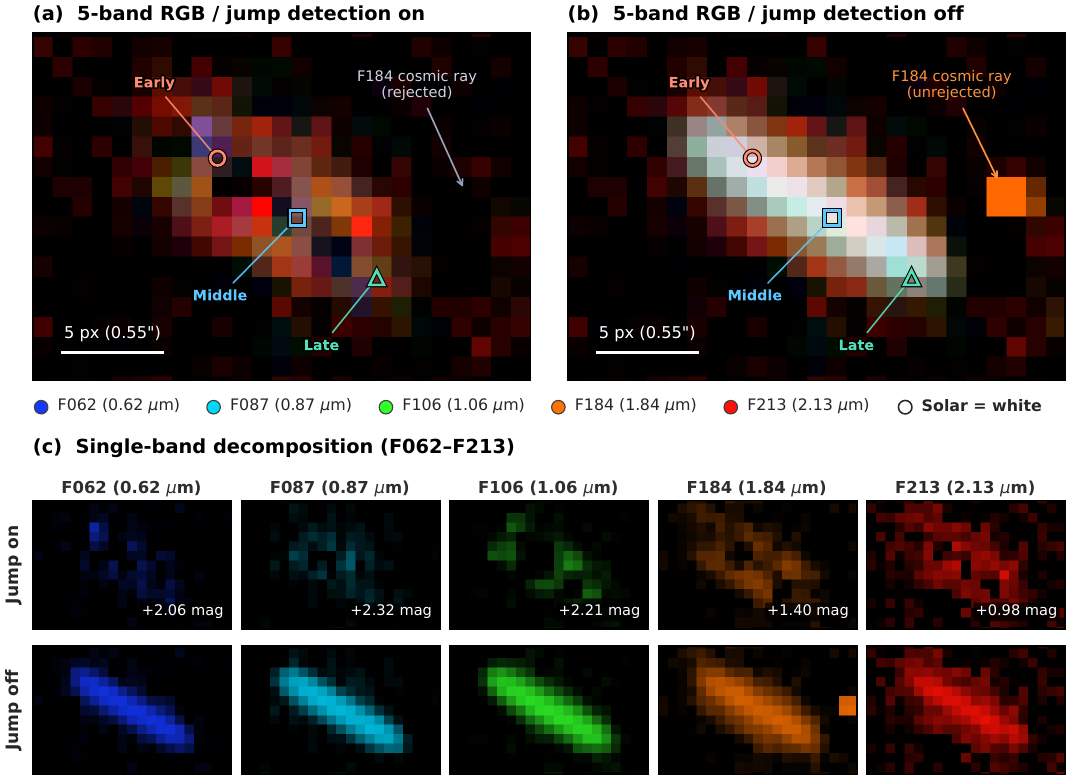}
\caption{Controlled five-band Level-1 jump-detection test on (67658) across sequential WFI03 exposures. (a,b) False-color composites mapping F062--F213 (0.62--2.13~$\mu$m) from blue to red with jump detection (a) enabled and (b) disabled. Each band is sky-subtracted, normalized to solar flux density on WFI03 so a flat solar reflectance renders as neutral white, subpixel-aligned on the jump-off trail centroids, and rendered with identical hue-preserving asinh stretches. Open symbols mark the early, middle, and late F087 trail pixels plotted in Figure~\ref{fig:case}a. (c) Individual filter cutouts shown on identical asinh stretches with jump detection on (top) and off (bottom); labels give $m_{\rm on}-m_{\rm off}$ in each band. Together, these cutouts show visually that enabling jump detection suppresses and reddens moving asteroid trails, whereas disabling it restores true reflectance at the cost of leaving nearby cosmic rays unrejected.}
\label{fig:rgb}
\end{figure*}

Figure~\ref{fig:rgb} shows the visual impact of toggling jump detection in a solar-white-balanced five-band composite of (67658). With jump detection enabled, the asteroid trail dims dramatically, loses much of its brightest core, and shifts distinctly toward red, while a nearby F184 cosmic ray is cleanly rejected (Figure~\ref{fig:rgb}a). With jump detection disabled, the bright trail structure returns with a near-white solar color, but the F184 cosmic ray reappears (Figure~\ref{fig:rgb}b). Separating the five filters shows that the apparent reddening reflects heavy suppression in F062, F087, and F106 alongside much weaker loss in F184 and F213 (Figure~\ref{fig:rgb}c), directly illustrating the trade-off between trail recovery and cosmic-ray rejection examined in Section~\ref{sec:limits}.

\begin{figure*}[t]
\centering
\includegraphics[width=0.95\textwidth]{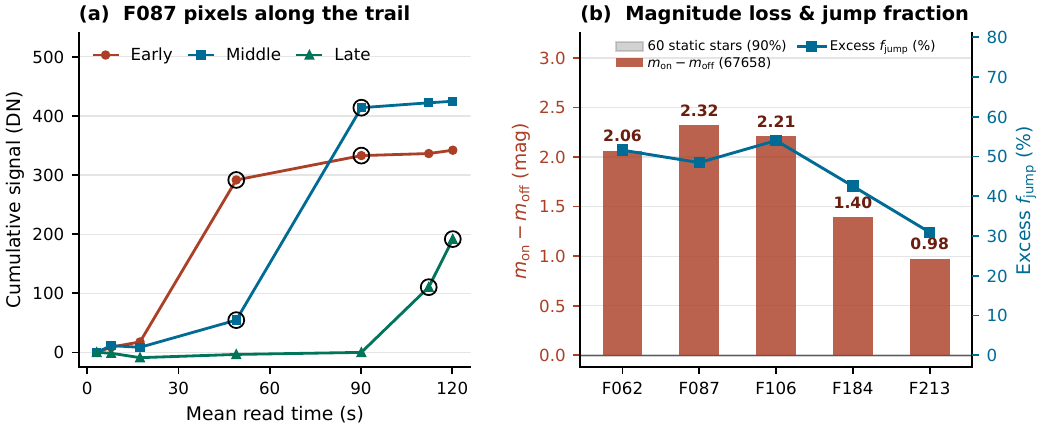}
\caption{Mechanism and chromatic severity of jump-induced flux loss for (67658). (a) Cumulative F087 signals in digital numbers (DN) at three pixels crossed early, midway, and late along the trail after subtracting a local sky ramp and the first resultant, with circles marking pipeline-flagged resultants. (b) Magnitude changes $m_{\rm on}-m_{\rm off}$ (bars, left axis) and excess aperture jump-flagged pixel fractions above local sky $f_{\rm jump}$ (squares, right axis) across the five filters. Both reductions share the same raw reads; the gray band near zero marks the central 90\% range of 150 stationary-source measurements on these frames ($<0.01$ mag), and the F106 aperture carries a possible stationary-source overlap flag. These diagnostics expose the physical mechanism behind artificial reddening: time-staggered pixel rises mimic cosmic rays individually yet trace a continuous moving trajectory across pixels, triggering far heavier clipping in sharper short-wavelength bands.}
\label{fig:case}
\end{figure*}

Figure~\ref{fig:case} explains both why this suppression occurs and why it reddens the colors. Along the F087 trail, abrupt signal rises occur progressively later in time along the asteroid's direction of motion as the source crosses successive pixels (Figure~\ref{fig:case}a). Viewed in any single pixel, each step closely resembles a cosmic-ray hit and triggers the ramp fitter's jump flag; viewed across adjacent pixels in space and time, however, those staggered jumps trace a continuous moving trajectory. Because Roman's PSF is narrower at shorter wavelengths, this per-pixel clipping is strongly asymmetric across filters (Figure~\ref{fig:case}b): enabling jump detection dims (67658) by 2.06--2.32 mag in F062--F106 versus 1.40 and 0.98 mag in F184 and F213. Because the F106 loss exceeds the F213 loss by 1.234 mag, toggling this single flag inflates the apparent F213/F106 aperture flux ratio by a factor of 3.12. Although sequential exposures allow rotational variation and the F106 aperture carries a possible stationary-source overlap flag, each band comparison uses the exact same exposure and aperture, isolating the pipeline-induced ratio change.

In contrast, 150 measurements of 60 persistent stationary sources across the same two dither groups (selected without screening on jump flags) show a median signed shift below 0.001 mag in absolute value (central 90\% from $-0.0071$ to $+0.0051$ mag). Jump detection thus leaves stationary photometry virtually unchanged while heavily suppressing moving trails.

\section{Readout-Level Validation of Archival Reconstruction}
\label{sec:recovery}
In this section, we tested how faithfully STScI's archived Level-2 reconstruction recovers moving-source photometry. Each Level-2 file stores the difference between a uniform-weight slope and the default optimal slope in \texttt{dumo}; adding \texttt{dumo} to \texttt{data} in double precision yields the archived uniform-weight image (hereafter UW). In \texttt{romancal}~1.2.0, the uniform branch ignores group-level jump and saturation flags, so UW alters both ramp weighting and flag handling while leaving the archived error and data-quality arrays unchanged. We therefore distinguish UW from an optimal fit with jump detection disabled (NJ).

To test archival reconstruction across all three commissioning readout patterns (120, 294, and 307 s), we combined the five WFI03 exposures with five longer exposures from programs 1020 and 1083 (10 exposures total; Appendix~\ref{app:mgd}). As a baseline unaffected by jump clipping, we formed the last-minus-first resultant difference (LFD),
\begin{equation}
 R_{\rm LFD}=\frac{S_N-S_1}{\bar t_N-\bar t_1},
\end{equation}
where $S_i$ is the $i$th of $N$ linearized resultants and $\bar t_i$ its mean read time, calibrated identically to NJ. As a second check, we adapted the group-differencing approach of \citet{GirmeniaMetchev2026} to track asteroid motion within each exposure using duration-weighted moving-aperture group differences (MGD; Appendix~\ref{app:mgd}). All five estimators (summarized in Table~\ref{tab:methods}) share the same raw reads and positions, so they evaluate internal photometric consistency rather than independent external truth.

Across 300 stationary-source controls in these ten exposures, UW tracks LFD tightly. For moving asteroids, screening for stationary-source overlaps and requiring an LFD signal-to-noise ratio $\ge 5$ yields 41 measurements across 20 tracks (Appendix~\ref{app:mgd}).

\begin{figure*}[t]
\centering
\includegraphics[width=\textwidth]{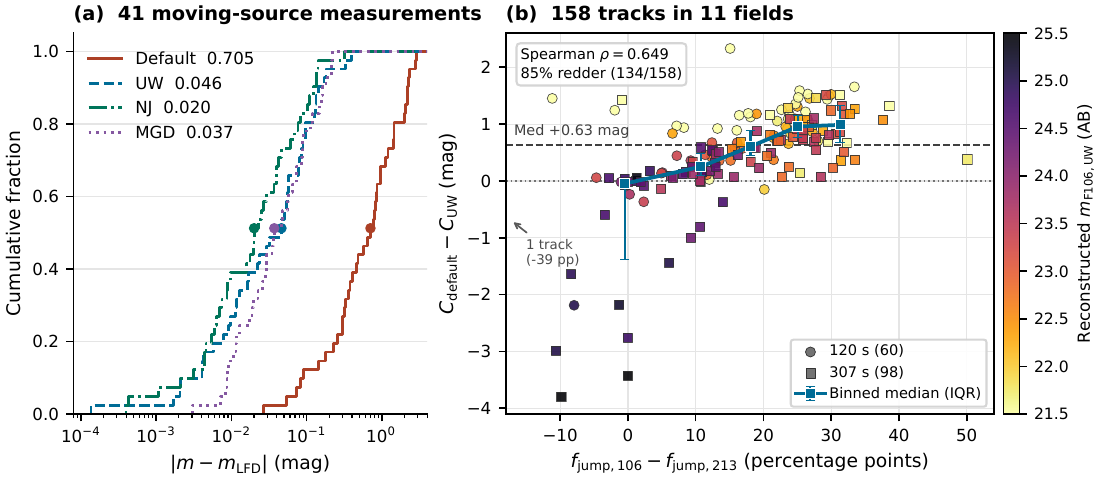}
\caption{Readout-level flux validation and survey-wide color reddening (two tests on different samples; methods are summarized in Table~\ref{tab:methods}). (a) Cumulative distributions of absolute magnitude differences from the jump-free last-minus-first resultant difference (LFD) for 41 moving-source measurements passing the LFD signal-to-noise cut, comparing default photometry, archived uniform-weight reconstruction (UW), no-jump Level-1 refits (NJ), and moving-aperture group differencing (MGD); points and legend values mark medians in magnitudes. (b) Changes in $C = m_{\rm F106} - m_{\rm F213}$ ($\Delta C = C_{\rm def} - C_{\rm UW}$) at fixed positions and epochs for 158 tracks versus the inter-band difference in excess jump fractions, colored by reconstructed UW F106 magnitude (circles: 120 s; squares: 307 s). The dashed line marks the overall median ($+0.631$ mag), the blue curve shows binned medians with interquartile ranges, and the arrow notes one track at $-39$ percentage points ($\Delta C = -0.677$ mag). Archival UW reconstruction recovers readout-level flux within 0.05 mag in the median, confirming that default jump detection introduces a widespread, brightness-dependent reddening bias across the commissioning survey.}
\label{fig:colors}
\end{figure*}

On these moving asteroids, archival reconstruction yields a striking improvement (Figure~\ref{fig:colors}a). Default photometry departs from LFD by a median absolute offset of 0.705 mag, whereas UW cuts that discrepancy by a factor of 15 to 0.046 mag---bringing UW closer to LFD than default in 36 of 41 measurements and approaching both NJ (0.020 mag) and MGD (0.037 mag). Equal track weighting and overlap exclusion preserve this ordering (Appendix~\ref{app:mgd}). Still, UW is not exact: eight measurements deviate from LFD by more than 0.10 mag (up to 0.393 mag), reflecting the higher noise and unflagged transients of uniform weighting. Although NJ and MGD match LFD slightly more closely, both require downloading and reprocessing full Level-1 resultant cubes. By contrast, UW is computed directly from archived Level-2 files and already agrees with LFD within $\sim 0.05$ mag, far smaller than the default reddening bias. We therefore adopt UW for the survey-wide analysis and evaluate its practical limits in Sections~\ref{sec:injection} and~\ref{sec:limits}.

% \begin{deluxetable}{lrrrr}
% \tablecaption{Differences in F106$-$F213 Color\label{tab:pairs}}
% \tablehead{\colhead{Track} & \colhead{Def$-$LFD} & \colhead{UW$-$LFD} & \colhead{NJ$-$LFD} & \colhead{UW$-$MGD}}
% \startdata
% 0144$^{\dagger}$ & $+1.249$ & $+0.009$ & $+0.016$ & $+0.007$ \\
% 0218 & $+1.329$ & $+0.012$ & $+0.001$ & $+0.017$ \\
% 0229 & $+0.491$ & $-0.007$ & $+0.103$ & $-0.039$ \\
% 0250 & $+0.355$ & $+0.026$ & $+0.005$ & $+0.110$
% \enddata
% \tablecomments{Signed differences in magnitudes for individual exposure pairs with LFD signal-to-noise ratios of at least five in both filters. IDs omit the prefix ROMAN-V4MP-. Tracks 0144 and 0218 have secure matches. $^{\dagger}$Track 0144 is (67658), whose F106 aperture may overlap a stationary source.}
% \end{deluxetable}

This flux recovery directly restores consistent broadband colors. Across all four tracks with qualifying LFD detections in both bands, default F106$-$F213 colors are redder than the readout-based reference by $+0.355$ to $+1.329$ mag, whereas UW recovers the reference colors to within 0.03 mag (per-track measurements are archived in the accompanying repository). Excluding the overlap-flagged (67658) epoch leaves three pairs in one field, and UW$-$MGD still reaches 0.110 mag on one track, reinforcing that shared-read checks measure internal consistency only. The direction of these default flux losses agrees with the F087 suppression reported by \citet{SarinRoman2026} using different apertures and exposure patterns.

\section{Population Color Bias and Target Selection}
\label{sec:color}
To determine whether this chromatic bias distorts asteroid colors across the commissioning survey, we analyzed candidate asteroid tracks across 12 program 1020 fields (at least three linked detections in two or more filters). Starting from 425 unique candidate tracks (Appendix~\ref{app:selection}), we construct two main samples. The first comprises 158 tracks (in 11 fields) with reliable two-band UW photometry and is used to quantify processing-induced color shifts. The second is a subset of 71 securely identified asteroids (in 10 fields) passing the two-band signal-to-noise cuts in both reductions and is used to assess the impact on spectroscopic target selection. We projected tangent-plane trajectories onto the detector grid and identified secure matches by propagating Minor Planet Center orbits \citep{MPCORB_2026} to Roman's position with light-time correction.

Using identical apertures, valid-pixel masks, and epochs isolates processing bias from rotational color variation. We screened out epochs where the asteroid trail potentially overlapped a background star using shifted comparison exposures (Appendix~\ref{app:selection}). Combining unflagged epochs in each filter with reduction-specific inverse sky-variance weights and requiring positive mean fluxes in both reductions plus UW signal-to-noise $\ge 5$ in F106 and F213 defines the 158-track color sample (Appendix~\ref{app:selection}). To avoid conflating processing artifacts with intrinsic asteroid redness, we distinguish two operational quantities from an asteroid's unknown intrinsic color $C_{\rm true}$: the processing-induced color shift between reductions, $\Delta C$, and the solar-relative color excess used for target selection, $E$. Letting $C = m_{\rm F106} - m_{\rm F213} = -2.5\log_{10}(F_{106}/F_{213})$ denote the AB color from calibrated fluxes $F_{106}$ and $F_{213}$, we define
\begin{align}
&\Delta C = C_{\rm def} - C_{\rm UW}, \\
&E = C - C_\odot,
\end{align}
where $C_\odot$ is the detector-averaged solar color (Appendix~\ref{app:selection}). Thus $\Delta C > 0$ measures a redder default color relative to UW without implying that an asteroid is intrinsically red, whereas $E$ determines whether a measured color qualifies as a red candidate.

The reddening bias is pervasive across the survey (Figure~\ref{fig:colors}b). Of 158 tracks, 134 (85\%) shift redward in default photometry, with a median $\Delta C = +0.631$ mag---a factor of 1.79 in the apparent long-to-short wavelength flux ratio. Moreover, $\Delta C$ tracks differential cosmic-ray flagging directly: the inter-band difference in excess jump-flagged pixel fraction, $f_{\rm jump,106} - f_{\rm jump,213}$, correlates strongly with $\Delta C$ (Spearman $\rho=0.649$, $p < 10^{-19}$), and the correlation persists separately in both the 120 s and 307 s exposures. Figure~\ref{fig:colors}b also shows that brighter asteroids suffer systematically stronger reddening.  \textbf{This is because brighter asteroids deposit more photons in each pixel as they pass, making their signals more likely to be mistaken for cosmic-ray hits.}

Sensitivity checks show that this reddening is neither a weighting artifact nor driven by a single field: common or equal epoch weights, a wider 3.4 pixel aperture, and leave-one-field-out tests all leave the median within $+0.566$ to $+0.689$ mag (Appendix~\ref{app:selection}). However, the median shift varies markedly with sample selection---spanning $+0.358$ to $+0.944$ mag across alternative signal-to-noise and orbit-match cuts (Appendix~\ref{app:selection})---showing that no single median offset can serve as a universal correction for individual asteroids.

\textbf{How often would an asteroid selected as a red candidate in default photometry fail to meet the same criterion after reconstruction?} To illustrate how strongly this bias impacts real observing decisions, we applied a post hoc spectroscopic selection criterion to the 71-asteroid follow-up sample. Selecting red candidates with solar-relative color excess $E > 0.50$ mag (Appendix~\ref{app:selection}), default photometry flags 62 of the 71 asteroids---nearly the entire sample---as red follow-up targets, whereas UW retains only 4 of those 62 and adds none. This stark drop persists across alternative $E$ thresholds, common weights, wider apertures, and exposure-weighted detector solar references (Appendix~\ref{app:selection}). \textbf{Thus, $94\%$ (58/62) of the initially selected red candidates no longer satisfy the selection criterion after reconstruction. }Because true intrinsic colors are unknown, these 58 changed decisions do not establish a false-positive rate, yet they demonstrate that ramp processing alone can completely transform a spectroscopic target list at fixed epochs.

\section{Absolute Flux and Color Recovery in Flight-Ramp Injections}
\label{sec:injection}
The comparisons above reveal substantial differences between photometric methods, but which method most accurately recovers the true asteroid flux? To answer this question, we injected synthetic asteroids of known brightness and motion into seven linearized Roman detector ramps from Section~\ref{sec:recovery}, spanning all three readout patterns and F062, F106, and F213. Using an empirical PSF built from field stars on each ramp, we injected trails at randomized positions and orientations across magnitudes 20.5--26.0 AB and trail lengths 0--35 pixels (1,470 trials total; Appendix~\ref{app:mgd}). Because injections enter after saturation screening and linearization, they isolate ramp fitting without testing source-induced saturation or nonlinearity.

\begin{figure*}[t]
\centering
\includegraphics[width=\textwidth]{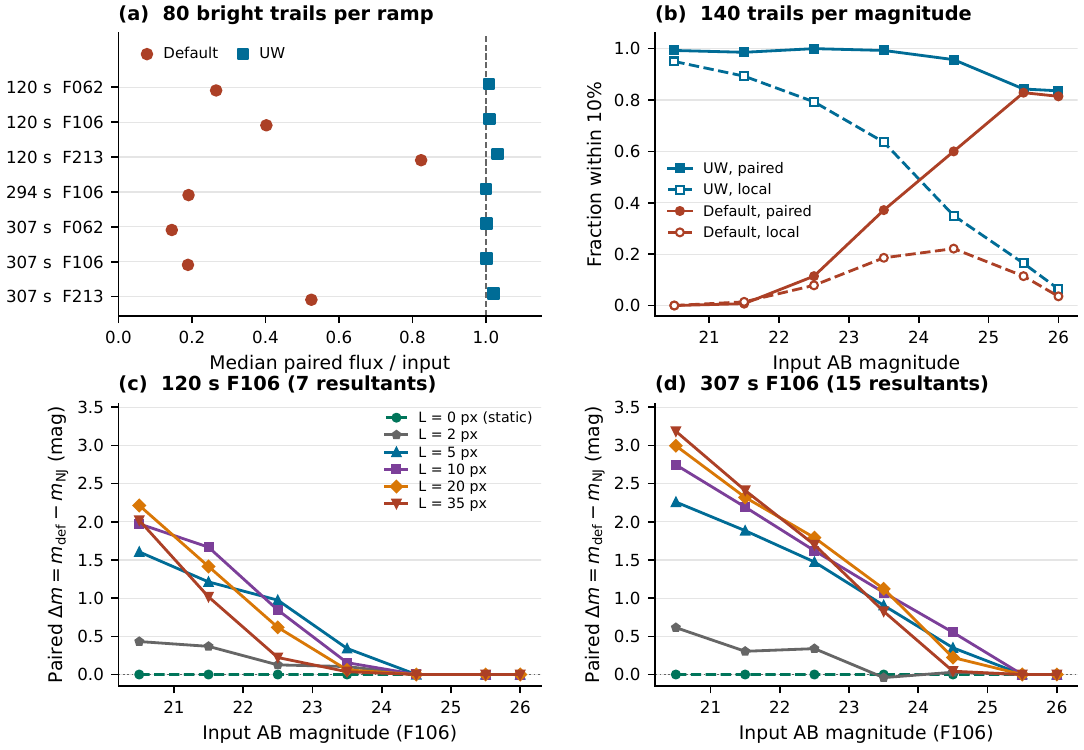}
\caption{Forced recovery of synthetic sources injected into seven linearized flight ramps (comparing default, archived uniform-weight UW, and no-jump NJ photometry; Table~\ref{tab:methods}). (a) Median incremental flux divided by input flux for 80 bright trails ($20.5$--$23.5$ AB, 5--35 pixels) per ramp; the vertical dashed line marks unity. (b) Fraction of trails within 10\% of input flux using the injection PSF aperture correction after subtracting the matched uninjected ramp (solid) or using local sky alone (dashed; 140 trails per magnitude). (c,d) Median paired magnitude loss $\Delta m = m_{\rm def}-m_{\rm NJ}$ versus input F106 magnitude by trail length ($L=0$--$35$ pixels; five placements per cell) for the 120 s (7-resultant) and 307 s (15-resultant) ramps. Stationary controls ($L=0$) show near-zero loss across all magnitudes, while moving-trail suppression grows with brightness and extends roughly 1 mag fainter in the longer 307 s ramp. Flight-ramp injections confirm that uniform-weight reconstruction removes nearly all ramp-fitting loss across trail lengths and readout patterns, leaving local sky noise as the practical limit for faint trails.}
\label{fig:injection}
\end{figure*}

We evaluate flux recovery in two ways across the 560 bright moving trails (20.5--23.5 AB, 5--35 pixels) and 420 faint trails (24.5--26.0 AB; Figure~\ref{fig:injection}a--b). First, we subtract the measurement at the same position before injection, isolating the response of the ramp-fitting algorithm (paired subtraction, solid curves). Second, we estimate the background from the surrounding sky, as in actual observations (local sky subtraction, dashed curves). With paired background subtraction, UW recovers 99.3\% of bright trails to within 10\% of their input fluxes (matching NJ and LFD), compared with only 12.3\% for default photometry. Under realistic local sky subtraction, the UW recovery fraction decreases to 81.8\% for bright trails and 19\% for faint trails (detailed counts and survey aperture-correction checks are given in Appendix~\ref{app:mgd}). These results identify two distinct limitations: jump rejection dominates the flux loss of bright moving sources, while local background fluctuations limit the photometric accuracy of faint sources.

The paired losses in default photometry are strongly chromatic, producing $+1.11$ mag of artificial F106$-$F213 reddening in 307 s ramps (versus $+0.78$ mag at 120 s; Figure~\ref{fig:injection}a and Appendix~\ref{app:mgd}). Breaking down the F106 loss by magnitude and trail length (Figure~\ref{fig:injection}c--d) confirms that stationary controls ($L=0$) suffer negligible loss across all magnitudes, whereas moving-trail suppression grows steeply with brightness, peaks at intermediate-to-long trails, and extends roughly 1 mag fainter in the 15-resultant 307 s ramp than in the 7-resultant 120 s ramp. Both injection tests assume known positions (omitting search completeness) with one background realization per ramp, and separate synthetic ramps confirm that motion alone drives chromatic losses even at zero pointing jitter (Appendix~\ref{app:jitter}).

\section{Single-Exposure Failure Modes and Recommendations}
\label{sec:limits}
If default photometry systematically reddens asteroids, can observers safely adopt UW without further checks? Two single-exposure tests reveal why both reductions must be examined together: the default reddening is robust across multi-epoch data, yet bypassing jump rejection exposes photometry to unflagged transients.

\begin{figure*}[t]
\centering
\includegraphics[width=\textwidth]{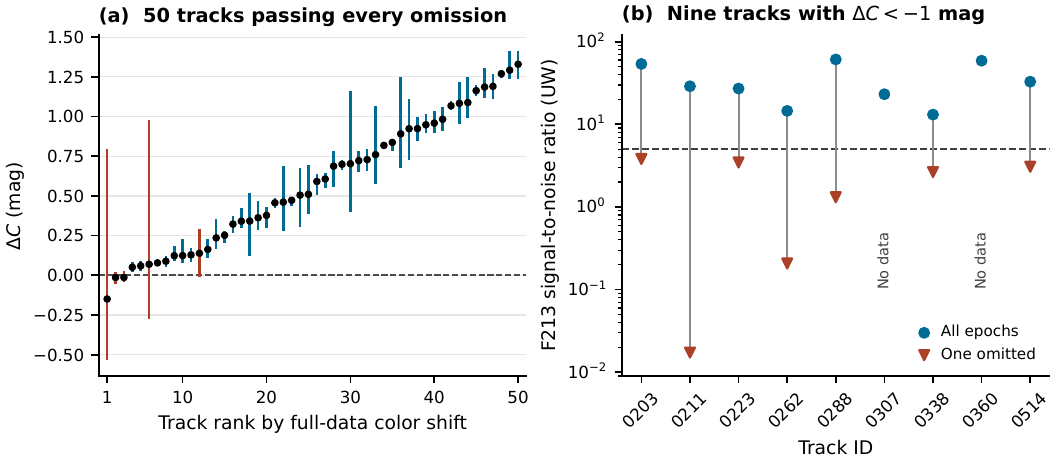}
\caption{Sensitivity to a single exposure. (a) Of 75 tracks observed at least twice per band, 50 meet the original selection after every single omission. Dots give the full-data color shifts. Lines span the shifts obtained by omitting each exposure in turn, with the five ranges crossing zero shown in red. These ranges measure sensitivity to the observations included. (b) For each extreme negative shift, triangles show the F213 signal-to-noise ratio after omitting the sole epoch with aperture jump flags. Two tracks have no remaining F213 data. The dashed line marks the selection threshold. Single-exposure omission tests confirm that default reddening is a persistent multi-epoch effect, whereas extreme red outliers in reconstructed photometry arise from unflagged single-exposure transients.}
\label{fig:omit}
\end{figure*}

First, omitting each exposure in turn across the 75 tracks observed at least twice per band shows that the reddening bias is not driven by isolated bad frames: 50 tracks remain eligible under every omission (Figure~\ref{fig:omit}a), and 45 stay redder in default photometry throughout. While this post hoc subset favors well-measured targets, it demonstrates that default reddening is a persistent multi-epoch effect.

Second, the opposite tail reveals the cost of ignoring jump flags. Nine of the 158 tracks show extreme negative shifts ($\Delta C < -1$ mag), appearing far redder \emph{after} reconstruction. Every one of these nine contains a single F213 exposure that brightened by 1.54--5.55 mag in UW, with 77--98\% of the excess flux concentrated in just three pixels. Removing that sole jump-flagged F213 epoch eliminates all nine tracks from the sample---two lose their only F213 exposure, and the other seven fall below the UW signal-to-noise cut (maximum remaining value 3.81; Figure~\ref{fig:omit}b). Direct read inspection in two cases reveals abrupt jumps of 9,872 and 591 DN, consistent with compact transient contamination restored when UW ignores group jump flags, though step amplitude alone cannot uniquely distinguish a particle hit from a bright moving source.

These complementary findings yield a simple three-step vetting workflow for Roman commissioning data. First, verify that a red candidate passes the color cut in both default and UW photometry. Second, check that omitting any single exposure does not remove it from the sample. Third, when the two reductions disagree, inspect the Level-1 readouts: sequential steps along the trail indicate jump clipping of real asteroid light (best checked with readout differences or a moving-source ramp fit; \citealt{Brandt2026}), whereas an abrupt spike in a few stationary pixels indicates an unflagged transient that should be excluded. Because our tests evaluate known positions, they cannot measure losses from initial track discovery, and future pipeline versions or observing patterns will require separate calibration.

The broader lesson extends across space-based infrared surveys that assume static per-pixel count rates during non-destructive readouts. Whereas onboard ramp processing in Euclid's Near-Infrared Spectrometer and Photometer (NISP) overestimates bright moving-source fluxes and requires correction for visible--near-infrared asteroid colors \citep{2026arXiv261213845P}, and jump rejection suppresses moving trails in JWST \citep{Brandt2026,GirmeniaMetchev2026}, Roman demonstrates that wavelength-dependent jump clipping can systematically redden multi-band colors and reshape follow-up target lists. Validating moving-source colors at the readout level is therefore essential before interpreting unusual asteroid reflectance slopes or committing spectroscopic follow-up time. \textbf{Beyond individual target selection, these biases have important implications for asteroid population studies. Because the magnitude of the bias depends on asteroid brightness and apparent motion, uncorrected photometry could introduce spurious correlations between color, size, and orbital properties. Correcting for these biases is therefore essential for reliably characterizing the compositional diversity of asteroid populations with Roman.}

\section*{Data and Software Availability}
Level-1 and Level-2 files are public at \href{https://mast.stsci.edu/}{MAST} (programs 1020 and 1083). The accompanying analysis package---including exposure IDs, paired photometry, synthetic solar AB magnitudes by detector, results from injection, jitter, and read-averaging tests, and scripts reproducing all figures and comparisons---is publicly available on GitHub at \url{https://github.com/XU-Haichao/roman-asteroid-jump-reddening}. We use program 1020 for colors; a companion study uses overlapping program 1083 data for the faint F106 magnitude distribution.

\begin{acknowledgments}
BL acknowledges support from the National Natural Science Foundation of China (No. 12650004) and the National Key R\&D Program of China (2024YFA1611803).
We used MAST observations from commissioning programs 1020 and 1083 of NASA's Nancy Grace Roman Space Telescope. The Association of Universities for Research in Astronomy operates STScI under NASA contract NAS5-26555 for Roman. Some of the simulations and analyses were carried out on the SilkRiver Supercomputer of Zhejiang University, located at the Zhejiang University Information Center. 

\noindent\textit{AI disclosure.} Google Gemini and OpenAI ChatGPT (Codex) assisted with analysis code, numerical checks, figure-generation code, literature comparisons, and manuscript drafting and revision. Figures were plotted from measured and simulated data.
\end{acknowledgments}
\facilities{Roman (WFI)}
\software{romancal \citep{RomancalRampFit2026}, stcal \citep{Stcal2026}, NumPy \citep{Harris2020}, SciPy \citep{Virtanen2020}, pandas \citep{McKinney2010}, Matplotlib \citep{Hunter2007}}

\appendix

\section{Photometric Validation and Robustness Tests}
\label{app:validation}

\begin{deluxetable*}{lllll}
\tabletypesize{\footnotesize}
\tablecaption{Summary of Photometric Reductions and Readout Estimators\label{tab:methods}}
\tablehead{
\colhead{Method} & \colhead{Input Product} & \colhead{Ramp Estimator / Weighting} & \colhead{Jump Flags} & \colhead{Role in This Letter}
}
\startdata
Default & \parbox[t]{2.9cm}{\raggedright Archived Level-2 (\texttt{data})} & \parbox[t]{4.8cm}{\raggedright Optimal likelihood ramp fit (\texttt{romancal}~1.2.0)} & Enabled & \parbox[t]{4.5cm}{\raggedright Baseline survey photometry (Sections~\ref{sec:switch}--\ref{sec:limits})} \\[10pt]
UW & \parbox[t]{2.9cm}{\raggedright Archived Level-2 (\texttt{data + dumo})} & \parbox[t]{4.8cm}{\raggedright Uniform-weight slope reconstructed in double precision} & Ignored$^{\dagger}$ & \parbox[t]{4.5cm}{\raggedright Primary archival workaround (Sections~\ref{sec:recovery}--\ref{sec:limits})} \\[10pt]
NJ & \parbox[t]{2.9cm}{\raggedright Reprocessed Level-1 (\texttt{\_uncal.asdf})} & \parbox[t]{4.8cm}{\raggedright Optimal likelihood ramp fit (\texttt{romancal}~1.2.0)} & Disabled & \parbox[t]{4.5cm}{\raggedright Causal toggle and readout check (Sections~\ref{sec:switch}, \ref{sec:recovery}, \ref{sec:injection})} \\[10pt]
LFD & \parbox[t]{2.9cm}{\raggedright Linearized Level-1 resultants} & \parbox[t]{4.8cm}{\raggedright Endpoint difference $(S_N-S_1)/(\bar t_N-\bar t_1)$} & None & \parbox[t]{4.5cm}{\raggedright Jump-free shared-read baseline (Section~\ref{sec:recovery})} \\[10pt]
MGD & \parbox[t]{2.9cm}{\raggedright Linearized Level-1 resultants} & \parbox[t]{4.8cm}{\raggedright Duration-weighted moving-aperture group differences} & None & \parbox[t]{4.5cm}{\raggedright Motion-tracking readout check (Section~\ref{sec:recovery}, Appendix~\ref{app:mgd})}
\enddata
\tablecomments{All five estimators share identical aperture positions and valid-pixel masks in paired comparisons. $^{\dagger}$In \texttt{romancal}~1.2.0, the archived uniform-weight branch ignores both group-level jump and saturation flags while leaving Level-2 error and data-quality arrays unchanged.}
\end{deluxetable*}

\subsection{Sample selection, uncertainties, and sensitivity checks}
\label{app:selection}

Paired default and UW photometry was measured at 5,534 positions along 426 program 1020 candidate tracks; removing one likely duplicate of (658)~Asteria left 5,528 positions along 425 unique tracks. Possible stationary-source overlaps were flagged using up to two shifted comparison images moved by at least $\max(7.5, L+5.5)$ pixels (where $L$ is the trail length in pixels), triggering a flag if any pixel within 3.6 pixels of the segment exceeded background by $>5\sigma$. After dropping overlap-flagged epochs, 322 tracks had positive mean fluxes in both bands and reductions, forming the pool for each signal-to-noise cut (the 158-track UW color sample draws on 314 F106 and 336 F213 unflagged measurements). Secure orbit matches against the Minor Planet Center catalog required propagated position and angular-velocity residuals within $3''$ and $0.35''\,{\rm hr}^{-1}$, respectively.

For each program 1020 exposure, let $N$ be the pixel centers in the capsule, $n$ the number usable in both reductions, and $B$ the pixels in the 5.5--9.5 pixel sky annulus remaining after up to three $3\sigma$ clipping iterations using the median absolute deviation (MAD) (requiring $\ge 25$ initial and $\ge 15$ final sky pixels). With sky median $b$, scatter $s$ ($1.4826\times{\rm MAD}$), pixel values $I_p$, and conversion factor $K$ (including empirical filter- and length-dependent aperture correction),
\begin{equation}
 F=K\,\frac{N}{n}\sum_{p\,{\rm valid}}(I_p-b),\qquad
 \sigma_F=K s\sqrt{N(1+N/B)} ,
\label{eq:sky}
\end{equation}
requiring $n\geq\max(5,\lfloor0.6N\rfloor)$. Band fluxes used weights $w_i=\sigma_{F,i}^{-2}$ with uncertainty $(\sum_i w_i)^{-1/2}$. These sky-based uncertainties omit source shot noise, read covariance, and aperture-correction error, and shared reads correlate errors between reductions \citep{2007PASP..119..768R}.

Across the 158 UW-selected tracks, common default, common UW, and equal epoch weights gave median shifts of $+0.621$, $+0.622$, and $+0.623$ mag (or $+0.610$ mag with equal weights at 3.4 pixel radius). All 41 single-epoch-per-band tracks shifted redward (median $+0.939$ mag), as did 60 of 75 multi-epoch tracks (median $+0.377$ mag across all 75). One field supplied 82 tracks; leave-one-field-out medians spanned $+0.566$--$+0.689$ mag. Across cuts, medians were $+0.358$ mag (322 positive-flux pairs), $+0.684$ mag (151 default-cut tracks), $+0.688$ mag (141 both-cut tracks), and $+0.944$ mag (74 secure matches). Of the 158 UW-selected tracks, 17 failed the default cut (median $-0.373$ mag), supplying seven of the nine cases with $\Delta C<-1$ mag because a single bright UW F213 epoch can raise signal-to-noise while driving $\Delta C$ negative (Section~\ref{sec:limits}).

We integrated the CALSPEC solar spectrum \citep{2014PASP..126..711B} through the \href{https://github.com/RomanSpaceTelescope/roman-technical-information/tree/14a9b0c98b0da723d0f2e4c6277956183c1fdd06/roman_technical_information/data/WideFieldInstrument/Imaging/EffectiveAreas}{WFI v8 effective areas} and averaged the 18 detector colors ($C_\odot=-0.57913$ mag). Among the 71 securely matched asteroids, thresholds of $E > 0.30$ and $0.70$ mag gave default versus UW counts of 66 versus 14 and 58 versus 3, respectively. At $E > 0.50$ mag (2.6 pixel radius), common default, common UW, and equal weights preserved the exact 62 and 4 lists; equal weights at 3.4 pixels gave 61 and 5. Averaging detector-specific solar flux densities with the asteroid weights changed only 2022~WM$_{44}$ ($E_{\rm UW}$ falling from 0.5004 to 0.4990 mag), leaving 3 UW targets.

\subsection{Group differencing and injection protocol}
\label{app:mgd}

The ten-exposure benchmark in Section~\ref{sec:recovery} combines the five 120.17 s WFI03 exposures (seven resultants from 38 frames sampled every 3.16247 s) with two 294 s WFI05 images (program 1083; F106, F158) and three 307 s WFI04 images (program 1020; F062, F106, F213; 15 resultants each); LFD spans 37, 92, and 96 frame intervals in the 120, 294, and 307 s patterns, respectively, using a common valid-pixel mask across the four full-frame images. The 300 stationary controls comprise the 150 WFI03 controls plus 30 compact peaks per added exposure, while retaining all 20 WFI03 moving-target epochs and 43 overlap-screened WFI04/WFI05 epochs (using opposite-half filter templates in program 1083) yields the 41 measurements across 20 tracks (9 securely matched contributing 22 epochs; 11 unmatched contributing 19) above an LFD signal-to-noise ratio of five.

For trail length $L$ over exposure time $T$, MGD centers each aperture midway between consecutive mean read times with segment length $L\Delta t_i/T$ ($\Delta t_i=\bar t_{i+1}-\bar t_i$), subtracts dark rate, applies the flat, local sky, and segment aperture correction, and combines rates $F_i$ as $\sum_i\Delta t_i F_i/\sum_i\Delta t_i$. Fixed linear apertures telescope to LFD, whereas moving apertures vary pixel weights across intervals. Dropping the two overlap-flagged epochs from the 41-measurement comparison changed only the MGD median (0.037 to 0.036 mag); equal track weighting across the 20 tracks gave median absolute LFD offsets of 0.482, 0.053, 0.039, and 0.047 mag for default, UW, NJ, and MGD, respectively.

For (67658), MGD recovered 95.0--97.4\% of LFD flux. Noiseless constant-source simulations along each trajectory yielded MGD/LFD ratios of 0.9802--0.9913 with recorded read averaging versus 1.0001--1.0036 for instantaneous group-mean sampling, showing that read averaging spreads light beyond nominal intervals and explains part of the deficit.

In the flight-ramp injections (Section~\ref{sec:injection}), each empirical PSF was built from 30 isolated compact peaks requiring $3\times3$ to $9\times9$ flux ratios $\ge 0.70$ (0.55 in F213), normalized within 12 pixels, negative-clipped, and renormalized after subpixel shifts, with aperture fractions from centered horizontal trails. Screened $69\times69$ pixel patches rejected $>4\%$ bad pixels. Motion was sampled three times per frame with Poisson draws using the local flat and detector-median gain, then averaged over the read pattern; UW used the rerun products, with matched valid pixels across branches before sky clipping. Each ramp placed five trails at randomized sky positions, orientations, and subpixel offsets across seven magnitudes (20.5--25.5 AB in unit steps, plus 26.0 AB) and six trail lengths (0, 2, 5, 10, 20, and 35 pixels); the resulting 1,470 trials included 245 stationary ($L=0$) and 245 two-pixel controls. Among the 560 bright moving trails, paired recovery within 10\% of input reached 556 (UW), 556 (NJ), and 555 (LFD) versus 69 (default; median 307 s recoveries of 0.145 in F062, 0.189 in F106, and 0.525 in F213), with nearly identical counts under survey aperture corrections (556, 555, 554, and 66). Under local sky subtraction alone, UW passed 458/560 bright trails (461/560 with survey corrections), falling from 133/140 at 20.5 AB to 89/140 at 23.5 AB, while faint-trail (24.5--26.0 AB) UW recovery fell from 369/420 (88\%) paired to 81/420 (19\%) with local sky alone.

\subsection{Asteroid motion and pointing jitter}
\label{app:jitter}

Across 143 program 1020 images we compared 825 compact peaks (selected in UW with default signal-to-noise $\ge 20$) against 298 overlap-free moving-target measurements. In 11 of 12 fields compact peaks had median $|{\rm def}-{\rm UW}|=0.0013$--0.0032 mag, reaching 0.165 mag in F16 (untested against pointing telemetry), yet moving targets exceeded compact peaks in every field despite differing brightness and selection.

We simulated 120 and 307 s ramps (F062, F106, F213) with an annular diffraction PSF convolved with a $0.028''$ Gaussian before pixel integration, reusing 480 fixed-background placements across five pointing models (zero offset; 3, 8, and 50 mas rms per-frame Gaussian offsets per axis; and a 0.1 Hz, 15 mas peak sinusoid plus 8 mas Gaussian; 2,400 trials). At zero jitter, a 21.5 AB, 10-pixel trail in 120 s gave median paired default recoveries of 0.123, 0.172, and 0.386 (F062, F106, F213), while stationary controls recovered 0.992--1.009 (120 s) and 0.991--1.006 (307 s). Across 270 placements (20.5--22.5 AB, 5--20 pixels), median absolute changes relative to zero jitter were 0.0060, 0.0074, 0.0067, and 0.0220 (3, 8, sinusoidal, and 50 mas), with individual excursions up to 0.280 even at 3 mas. Motion alone therefore drives strong chromatic losses in the model, though single pointing histories per configuration prevent isolating jitter in individual flight exposures.

\bibliographystyle{aasjournalv7}
\bibliography{references}

\end{document}